\providecommand{\reviewversion}{1}
 \PassOptionsToPackage{hyperfootnotes=false}{hyperref}
 \ifnum\reviewversion=1
   \documentclass[11pt,a4paper]{article}
   \usepackage{manuscript-review}
 \else
   \documentclass[a4paper,fleqn]{cas-sc}
 \fi
 \usepackage[numbers,square,sort&compress]{natbib}
 \usepackage{siunitx}
 \usepackage[mathlines]{lineno}
 \usepackage{placeins}
 \ifnum\reviewversion=0
 \ExplSyntaxOn
 \keys_set:nn { stm / mktitle } { nologo }
 \AddToHook{env/keywords/after}{\box_gset_wd:Nn \g_stm_key_box {0pt}}
 \AtBeginDocument{\seq_if_empty:NT \g_stm_orcid_seq {\cs_set_eq:NN \printorcid \prg_do_nothing:}}
 \ExplSyntaxOff
 \fi

\begin{document}
 \shorttitle{Rapid Detector Characterization Using a Sparsely Connected Neural Network}
 \shortauthors{K. Zhang et al.}
 \title[mode=title]{Rapid Detector Characterization Using a Sparsely Connected Neural Network Based on Full-Energy Peak Efficiency Responses}

 \author[1,2]{Kainan Zhang}
 \credit{Conceptualization, Data Curation, Formal analysis, Methodology, Validation, Visualization, Writing - Original Draft}
 \author[1,2,3]{Zhen Wu}
 \credit{Conceptualization, Formal analysis, Methodology, Project administration, Supervision}
 \author[1,2]{Pengwen Su}
 \credit{Conceptualization, Data Curation, Methodology, Validation}
 \author[1,2]{Hui Zhang}
 \credit{Data Curation, Supervision}
 \author[1,2]{Rui Qiu}
 \credit{Funding acquisition, Supervision}
 \author[1,2]{Junli Li}
 \cormark[1]
 \ead{lijunli@mail.tsinghua.edu.cn}
 \credit{Funding acquisition, Supervision}

 \affiliation[1]{organization={Department of Engineering Physics, Tsinghua University},
                 citysep={},city={Beijing},postcode={100084},country={China}}
 \affiliation[2]{organization={Key Laboratory of Particle and Radiation Imaging, Tsinghua University, Ministry of Education},
                 citysep={},city={Beijing},postcode={100084},country={China}}
 \affiliation[3]{organization={Nuctech Company Limited},
                 citysep={},city={Beijing},postcode={100084},country={China}}
 \cortext[1]{Corresponding author, Junli Li, Tsinghua University, Beijing 100084, China, (+86)010-62776266}

 \begin{abstract}
 Full-energy peak efficiency (FEPE) is a key quantity in  gamma-ray spectrometry. Simulation offers a convenient way to determine FEPE in different measurement scenarios, and requires a geometrical model that reproduces the actual detector response. Experimental calibration results can be used to establish or refine it. However, operators must repeatedly adjust  parameters manually and use these values in particle transport simulations until agreement with the measurements.To simplify this computationally intensive and time-consuming process, we developed a sparsely connected neural network based on physical priors. The network takes the fixed geometrical parameters and experimental FEPE values of a single-ended coaxial high-purity germanium (HPGe) detector as inputs and determines its crystal length, crystal radius, and dead-layer thickness. To generate the training set, we sampled parameter values around those of 20 in-service detectors and obtained the corresponding FEPE values through Monte Carlo simulations. We designed problem-specific penalty terms and used them to train the network.For 13 detectors with experimental calibration data, the FEPE values simulated using the key parameters predicted by the trained network agreed with the measurements. The absolute relative difference between simulated and experimental FEPE values exceeded 10\% for only 2 of the 130 detector-energy pairs. This indicates that the network can accurately predict the key geometrical parameters from experimental data.This framework can be extended to detectors of various types and geometries. It provides a simple and accurate way to apply experimental calibration results to particle transport simulations and to characterize key geometrical parameters with high precision from those results.
 \end{abstract}
 \begin{highlights}
   \item First use of a neural network to infer detector geometry from measured FEPE curves.
   \item Sampling parameters of 20 in-service detectors enabled simulation-based training.
   \item Physics-guided connections and penalties improved generalization to measured data.
 \end{highlights}


 \maketitle
 \hypersetup{
   pdfauthor={Kainan Zhang, Zhen Wu, Pengwen Su, Hui Zhang, Rui Qiu, Junli Li},
   pdfsubject={Nuclear Instruments and Methods in Physics Research Section A},
   pdfkeywords={High-purity germanium detectors, Monte Carlo Simulation, Machine Learning, Detector Characterization, Detector Geometry}
 }
 %\linenumbers
 
 \section{Introduction}
 
 High-purity germanium (HPGe) detectors are widely used in gamma-ray spectrometry to identify radionuclides and determine their activities. In quantitative gamma-ray spectrometry, the full-energy peak efficiency (FEPE) of the detector must be known at the energies of the gamma rays used in the analysis~\cite{ref01}. Since FEPE depends on both the gamma-ray energy and the source-to-detector geometry, the detector must be calibrated for the measurement conditions of interest~\cite{ref02,ref03}. Experimental calibration with standard sources can provide accurate FEPE values over a wide energy range. In practice, however, the available standard sources and experimental setups cover only a limited range of measurement scenarios~\cite{ref04,ref05}. Even when the gamma-ray energies of interest lie within the calibration range, the experimental FEPE curve generally cannot be applied directly to measurements made under different conditions.
 
 Monte Carlo simulation of particle transport allows FEPE to be calculated for a variety of measurement scenarios~\cite{ref06}. To extend an experimental calibration to these scenarios, the measured FEPE values can be used to establish or refine a parameterized model of the detector~\cite{ref07}. Once the model reproduces the experimental FEPE curve in the calibration setup, the same detector model can be used in subsequent simulations with the source and its surroundings specified according to the actual measurement conditions~\cite{ref08,ref09}.
 
 The nominal parameters provided by the manufacturer are often insufficient to reproduce the experimental FEPE curve~\cite{ref10,ref11}. Radiography and measurements with collimated sources have shown that even when the overall crystal dimensions agree with the nominal values, uncertainties may remain in the size and position of the active volume~\cite{ref12,ref13,ref14}. Moreover, the FEPE response of a detector may change over time, depending on its operating history and environmental conditions~\cite{ref15,ref16}. A model that initially reproduced the measured response may therefore need to be updated. For example, after several thermal cycles and a prolonged shutdown, Ramírez García et al.~\cite{ref17} reassessed the effective dead-layer thickness of their detector and used the new value in subsequent simulations.
 
 In establishing or refining a detector model, the key geometrical parameters are determined from experimental data so that the model reproduces the measured response. This procedure is known as detector characterization~\cite{ref09,ref18,ref19}. To characterize a detector manually, the operator first simulates the calibration experiment using the nominal parameters or those obtained in a previous characterization. The operator compares the simulated and experimental FEPE curves and decides which parameters to adjust and by how much~\cite{ref11,ref20}. Each adjusted set of parameters is entered into the Monte Carlo simulation to obtain a new FEPE curve~\cite{ref21,ref22}. This process is repeated until the two curves agree within a specified tolerance. The adjustments rely heavily on the operator's experience, and the repeated particle transport calculations make characterization computationally intensive and time-consuming~\cite{ref23,ref24}.
 
 The differences between simulated and experimental FEPE values can also guide an automated search for detector parameters. Guerra et al. coupled differential evolution with PENELOPE to fit a detector model to reference FEPE values for one measurement geometry~\cite{ref25}. They subsequently extended the method to fit two geometries simultaneously~\cite{ref26} and applied both procedures to experimental data, testing the resulting models with other reference materials and measurement geometries~\cite{ref27}. In these and related applications of evolutionary algorithms~\cite{ref28,ref29}, the algorithm selects new parameter sets for simulation, reducing the need for manual intervention. The time required to evaluate these parameter sets can still be substantial. Murphy et al.~\cite{ref23} reported that their automated optimization with GESPECOR could take several hours, depending on the number of experimental FEPE curves included in the fit.
 
 One way to reduce this computational cost is to limit the number of parameter sets evaluated by Monte Carlo simulation. In characterizing a collimated HPGe detector, Casas-Molina et al.~\cite{ref30} used Bayesian optimization to select the next set of simulations on the basis of previous results. Another approach is to approximate the dependence of FEPE on the detector parameters from simulations performed in advance. Arectout et al.~\cite{ref31} used a factorial design to identify the most influential parameters and fitted regression equations to the simulated efficiencies. Gurau et al. used grid interpolation~\cite{ref32} and subsequently a multiplicative model~\cite{ref33} to approximate the efficiencies calculated by GESPECOR. These approximations allow the parameters to be fitted to reference efficiencies without repeating the transport calculation at each step.
 
 Machine learning provides another means of approximating the detector response. For a given HPGe detector, neural networks and other regression methods have been used to predict FEPE at different gamma-ray energies and source positions~\cite{ref34,ref35} and for samples of different geometries~\cite{ref36}. By varying the detector geometry in their simulations, Yesilkanat et al.~\cite{ref37} trained regression models to predict the coefficients of the efficiency curve from the geometrical parameters of the detector.
 
 In detector characterization, the experimental FEPE curve is already available. A model that predicts FEPE can therefore be used to find the geometrical parameters for which the predicted efficiencies agree with the measurements. Dey et al.~\cite{ref38} used an empirical relation fitted to simulated efficiencies to estimate the active diameter of a germanium detector from its measured relative efficiency at \SI{1.332}{\mega\electronvolt}, with the active length held fixed. Yoon et al.~\cite{ref24} trained neural networks to predict FEPE ratios relative to a reference geometry and proposed searching a grid of geometrical parameters for the best agreement with experimental data.
 
 A separate search can be avoided by predicting the parameters directly from the detector response. Levashko et al.~\cite{ref39} used simulated $^{133}\mathrm{Ba}$ spectra to train and evaluate a neural network that estimated the full charge collection depth and the dead-layer fraction. Thong et al.~\cite{ref40} used measured FEPE values to estimate the outer dead-layer thickness of a p-type HPGe detector. They trained linear regression and random forest models on simulated efficiencies and applied them to measurements made with the same detector eight years apart.
 
\begin{figure}[pos=!htbp]
   \centering
   \includegraphics[width=16cm]{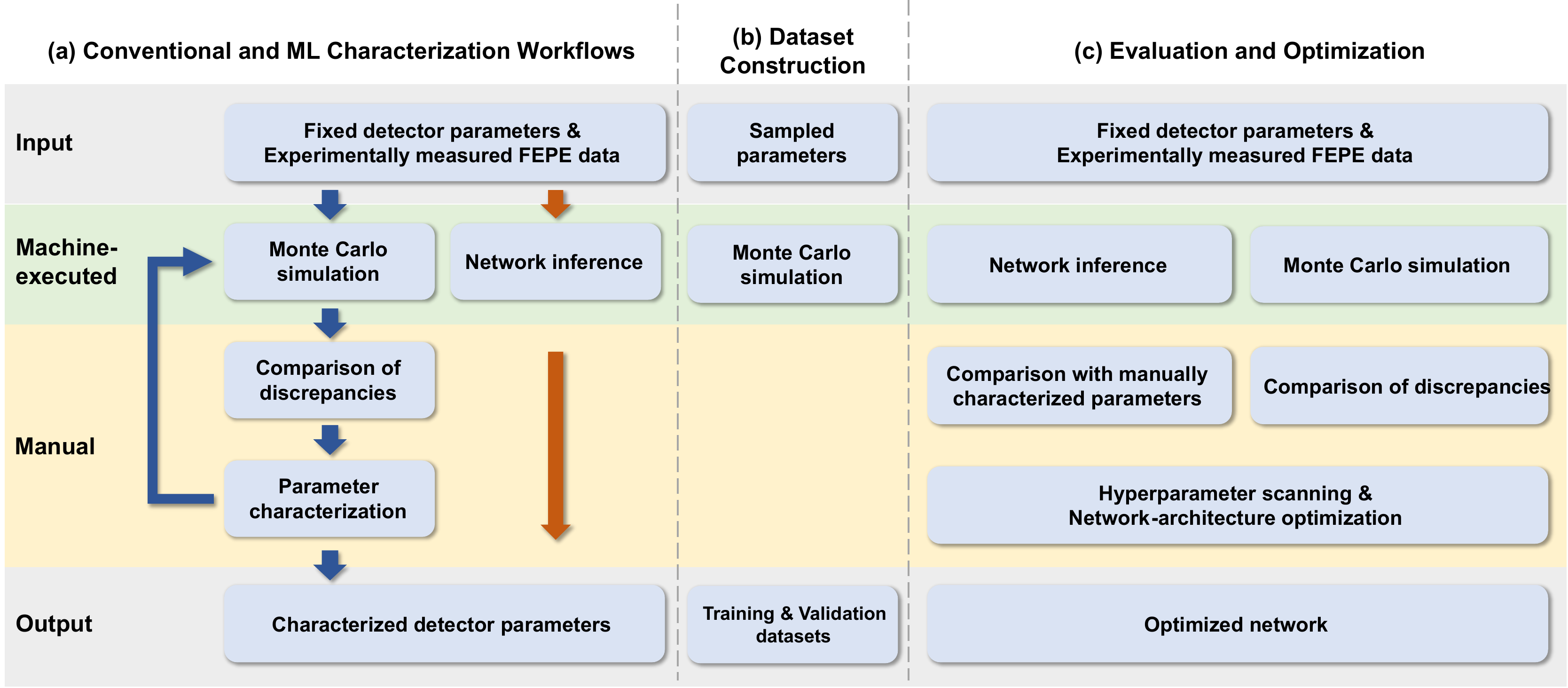}
   \caption{Overall framework of this study. (a) Comparison of manual characterization and characterization using the trained network. (b) Generation of the training and validation sets by Monte Carlo simulation. (c) Evaluation and optimization of the network using experimental calibration data.}
   \label{fig:1}
 \end{figure}

 In this study, we developed a method for rapid characterization of single-ended coaxial HPGe detectors from their experimental FEPE curves. We used a single sparsely connected multilayer perceptron (MLP) based on physical priors to characterize detectors of different specifications. For each detector, the network takes the experimental FEPE values and the fixed geometrical parameters as inputs and predicts the key geometrical parameters of the detector model. As illustrated in Fig.~\ref{fig:1}(a), a single forward pass through the trained network replaces the repeated trials involved in manual characterization.
 
 Of the 20 in-service detectors included in this study, 13 had experimental FEPE calibration data. We therefore generated the training set by sampling parameter values around those of the 20 detectors and using Monte Carlo simulations to obtain the corresponding FEPE curves. We introduced problem-specific penalty terms to guide the network toward physically reasonable parameter values during training. To evaluate the trained network on experimental data, we used the parameters predicted for each of the 13 detectors to simulate the corresponding calibration experiment. We then compared the simulated FEPE curve with the experimental curve used as input to the network to evaluate the network performance of characterizing a detector based on the experimental calibrations.
 
 \section{Methods}\label{sec:methods}
 
 \subsection{Detector instances}
 
 We included 20 in-service single-ended coaxial HPGe detectors in this study. Of these, 19 were manufactured by ORTEC and one by Canberra. Thirteen of the ORTEC detectors had already undergone experimental FEPE calibration, in which FEPE values were measured for the characteristic gamma rays of different radionuclides.
 
 \subsection{Parameterized detector model}
 
\begin{figure}[pos=!htbp]
   \centering
   \includegraphics[width=0.60\linewidth]{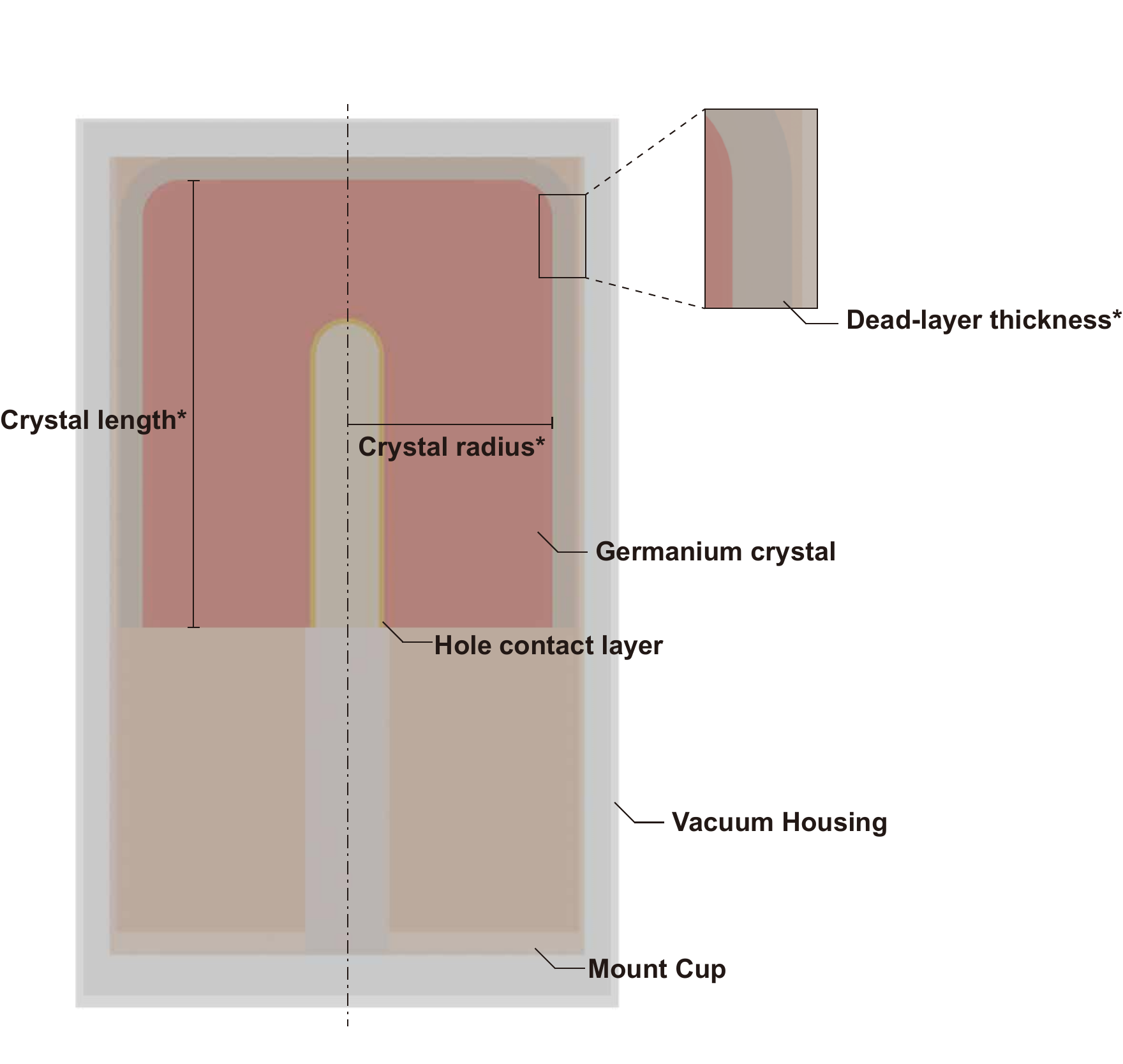}
   \caption{Schematic of the parameterized detector model (not to scale). Asterisks mark the three key geometrical parameters to be determined during characterization.}
   \label{fig:2}
 \end{figure}

 We introduced a parameterized model for single-ended coaxial HPGe detectors (Fig.~\ref{fig:2}). The model describes several key geometrical features and components of these detectors, including the vacuum housing, the mount cup, a cylindrical germanium crystal with a rounded front edge and a borehole for the electrode, and the dead layer on the crystal surface.
 
 The dead layer follows the shape of the germanium crystal and extends uniformly outward from its surface, covering the crystal.
 
 \subsection{Experimental calibration}\label{sec:calibration}
 
 For each of the 13 calibrated detectors, the spectral response was measured with point sources of selected radionuclides placed 25 cm above the detector endcap surface. The experimenters then read the counts in the characteristic gamma-ray peaks from the spectra and used the actual activities of the radionuclides to calculate FEPE at different gamma-ray energies, thereby obtaining the FEPE curve.
 
\begin{figure}[pos=!htbp]
   \centering
   \includegraphics[width=0.68\linewidth]{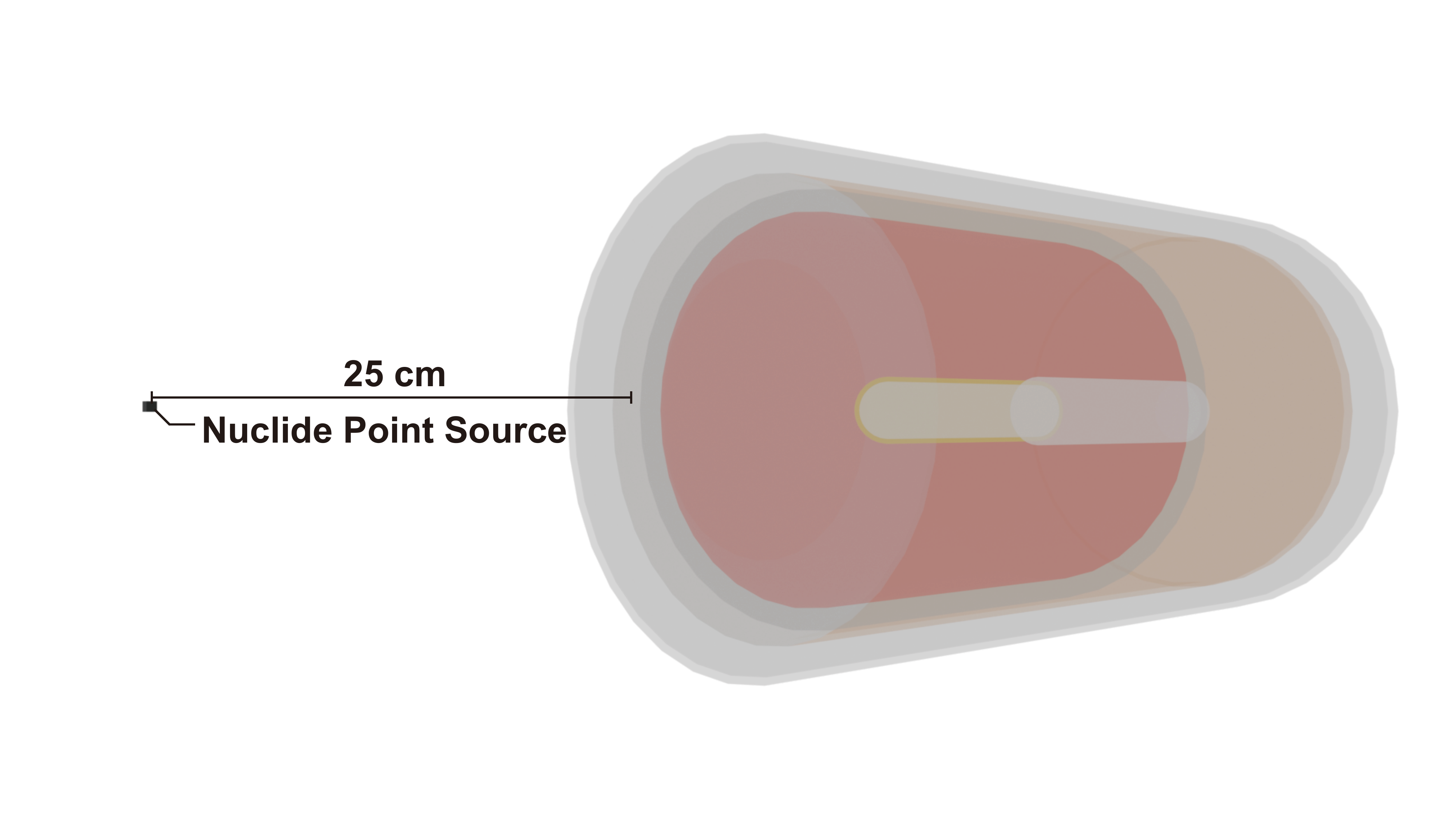}
   \caption{Schematic of the experimental setup. The radionuclide point source was placed 25 cm above the detector endcap surface for the measurement.}
   \label{fig:3}
 \end{figure}

 Figure~\ref{fig:3} shows the experimental geometry.
 
 Although the measurement geometry was the same for all detectors, the radionuclides used and the characteristic peaks selected for analysis varied slightly among the experiments. A review of all 13 experiments showed that each included efficiency measurements at the 10 energies of the three radionuclides listed in Table~\ref{tab:1}.
 
 \begin{table}[pos=!htbp]
   \caption{The 10 characteristic gamma-ray peak energies examined on the detector FEPE curves in this study and the corresponding radionuclides.}
   \label{tab:1}
   \centering
   \begin{tabular*}{\columnwidth}{@{\extracolsep{\fill}}ll@{}}
     \toprule
     Radionuclide & Characteristic gamma-ray energies (\si{\kilo\electronvolt}) \\
     \midrule
     $^{241}\mathrm{Am}$ & 59.537 \\
     $^{133}\mathrm{Ba}$ & 80.998 \\
     $^{152}\mathrm{Eu}$ & 121.78, 244.70, 344.28, 443.97, \\
                         & 778.90, 964.06, 1112.1, 1408.0 \\
     \bottomrule
   \end{tabular*}
 \end{table}
 
 \subsection{Simulation of the detector response}
 
 We simulated the detector response using Geant4 v10.4. We constructed the detector model described above in the Geant4 geometry module and assigned each component the material used in the actual detector. We designated the germanium crystal as the scoring volume.
 
 We placed the gamma-ray point source 25 cm above the detector endcap surface. In the simulation geometry, the center of the endcap surface was at the origin, and the detector lay below the $xy$ plane, on the negative $z$ side. The source was therefore at $(0, 0, 250\,\mathrm{mm})$.
 
 For simplicity, we ran a separately monoenergetic simulation at each of the 10 characteristic gamma-ray energies listed under “Experimental calibration” (Section~\ref{sec:calibration}) instead of simulating gamma-ray emission from the three radionuclides. The monoenergetic point source emitted photons isotropically. Each simulation used $10^7$ emitted particles, both in generating the training set and in the subsequent evaluation.
 
 \subsection{Detector characterization}
 
 \subsubsection{Characterization procedure and choice of acceptance criterion}
 
 Once the experimental FEPE curve of a detector is available, it is first compared with the FEPE curve simulated using the nominal detector parameters or the values from the previous adjustment. The simulated FEPE curve is generally obtained by Monte Carlo simulation of particle transport in the measurement setup.
 
\begin{figure}[pos=!htbp]
   \centering
   \includegraphics[width=16cm]{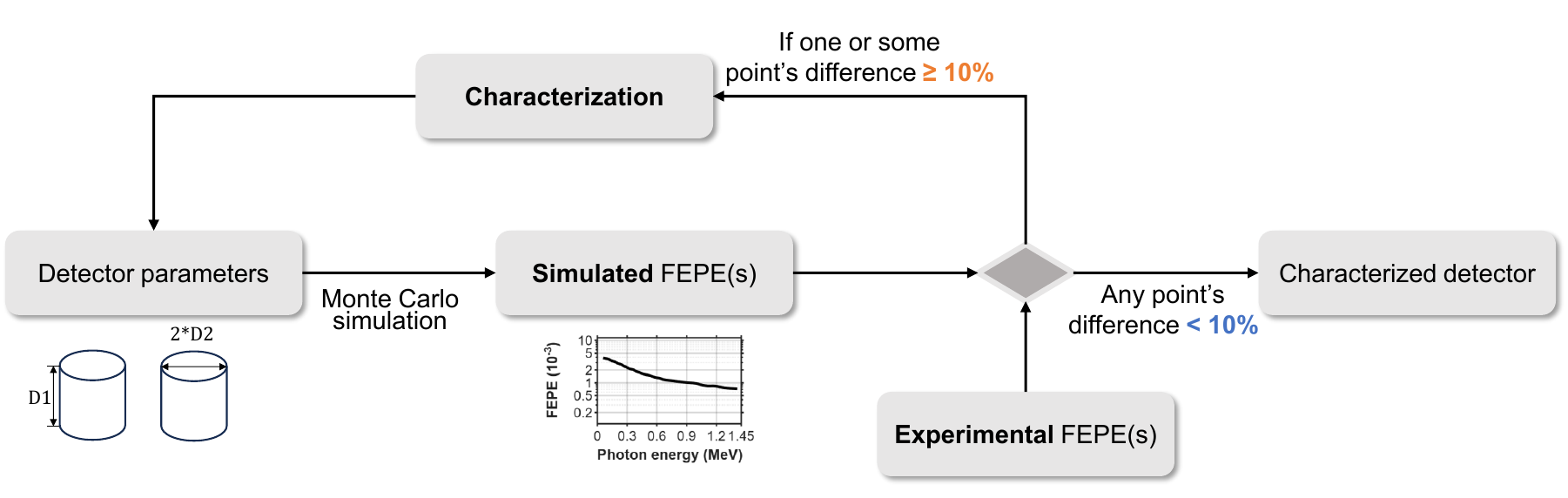}
   \caption{Schematic of the detector characterization procedure.}
   \label{fig:4}
 \end{figure}

 The geometrical parameters of the detector model are then adjusted according to the differences between the two curves. Each adjusted set of parameters is entered into the simulation to obtain a new FEPE curve. This process is repeated until the simulated curve agrees with the experimental curve. Figure~\ref{fig:4} illustrates this procedure.
 
 In practice and in this study, we consider characterization complete when the absolute relative difference between the experimental and simulated FEPE values is less than 10\% at every energy measured in the experiment.
 
 \subsubsection{Detector parameters selected for characterization}
 
 We selected three key geometrical parameters for characterization, namely crystal length, crystal radius, and dead-layer thickness. We used these parameters to simulate and characterize either the difference between the actual detector response and the response obtained with the nominal parameters or changes in the response over time.
 
 In manual detector characterization, we also adjust these three parameters and use nominal or empirical values for the remaining geometrical parameters. In this study, we separately simulated and quantified the effect of varying each of the three parameters on the detector FEPE curve.
 
 \subsection{Machine learning}
 
 \subsubsection{Network architecture}
 
 The network is a multilayer perceptron (MLP) with several small MLP blocks at the input. These blocks assign relative weights to the different inputs, increasing the representational capacity of the network to some extent. The MLP also uses sparse connections guided by physical priors.
 
 The detection efficiency for relatively low-energy photons is particularly sensitive to the dead-layer thickness at the front surface. For relatively high-energy photons, it is particularly sensitive to the crystal length along the direction of photon incidence. Predicting the geometrical model from the detector response is an inverse problem. The predictive performance of the network depends in part on how well its predictions reflect these known physical relationships.
 
 We therefore connected some neurons in the first hidden layer only to the efficiency inputs for the corresponding energy range and the fixed geometrical parameters.
 
 The network inputs are the experimental FEPE values at the 10 energies common to all 13 experiments and the fixed geometrical parameters of the detector. These fixed parameters include all geometrical parameters except the three selected for characterization. The network outputs the values of these three parameters.
 
\begin{figure}[pos=!htbp]
   \centering
   \includegraphics[width=16cm]{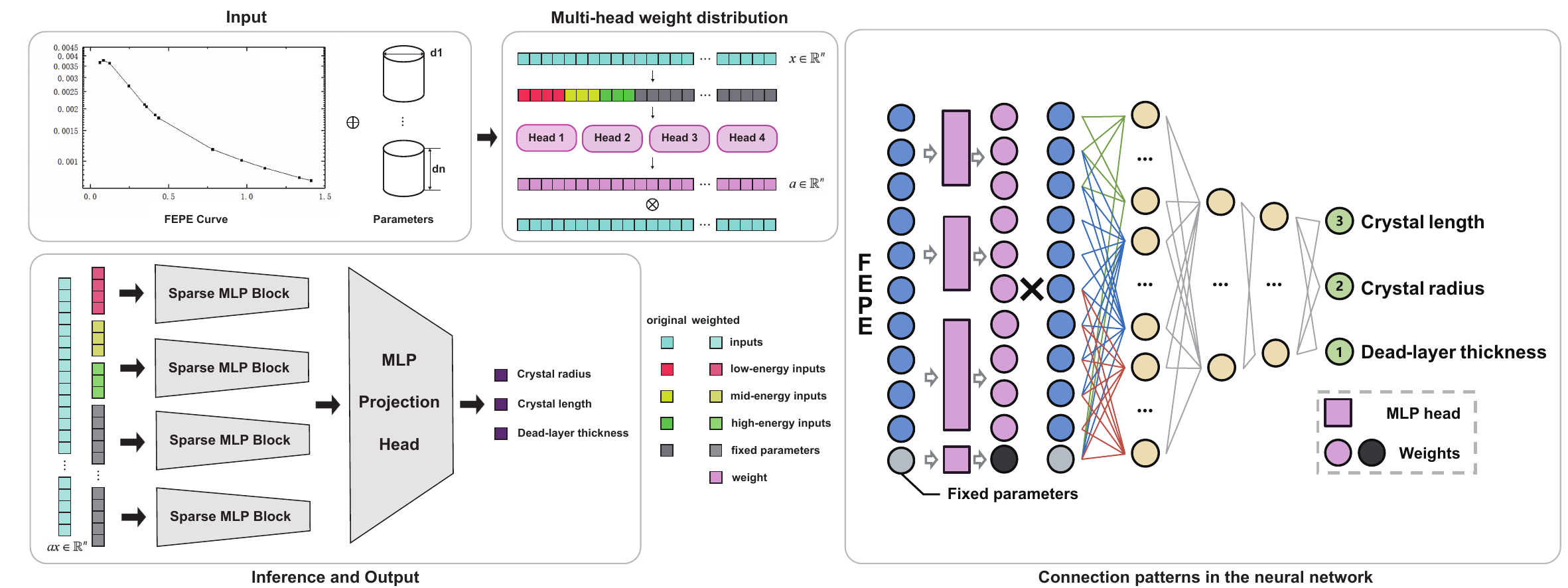}
   \caption{Connection patterns and architecture of the neural network. Small MLP blocks first predict weights for the inputs. The weights are multiplied element-wise by the corresponding input values, and the products are fed into the main MLP. The first hidden layer of the main MLP contains three groups of neurons, all connected to the weighted values of the fixed parameters. The three groups are also connected to the detection efficiencies for relatively high-energy photons (green lines), intermediate-energy photons (blue lines), and relatively low-energy photons (red lines), respectively. Through connections to neurons in the subsequent hidden layers, the network outputs predictions of crystal length, crystal radius, and dead-layer thickness.}
   \label{fig:5}
 \end{figure}

 Figure~\ref{fig:5} shows the architecture of the network we developed.
 
 \subsubsection{Generation of the training set}
 
 We had experimental response data for only 13 detectors. These data were insufficient to train a network with high representational capacity. We therefore sampled the geometrical parameters of the detectors, particularly those to be adjusted. We used the sampled parameters in Monte Carlo simulations to obtain the corresponding energy responses and trained the network on the resulting pairs of detector parameter sets and FEPE curves.
 
 The sampled parameters included the three parameters to be adjusted during characterization, namely crystal length, crystal radius, and dead-layer thickness. We also found that the radius and length of the borehole for the electrode varied considerably among the models of the 20 actual detectors in this study. Since these dimensions also affect the FEPE response, we sampled them as well.
 
\begin{figure}[pos=!htbp]
   \centering
   \includegraphics[width=0.54\linewidth]{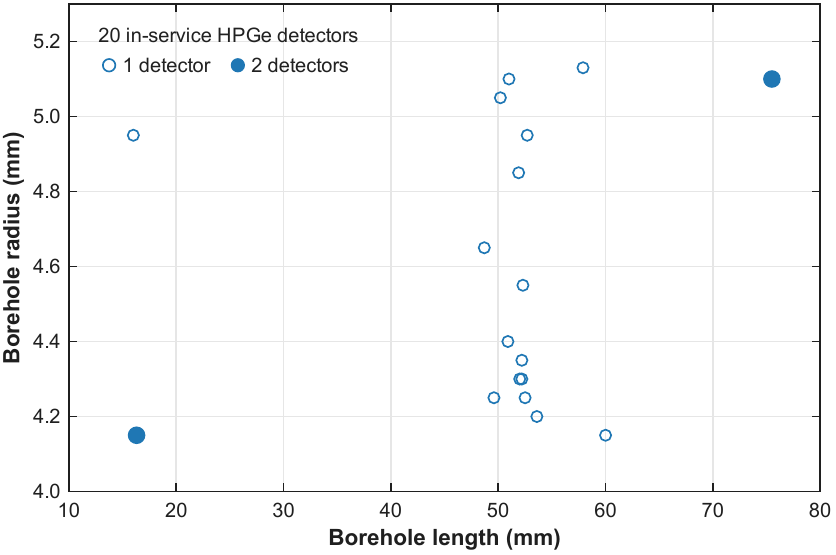}
   \caption{Distribution of borehole radius and borehole length among the 20 in-service detectors included in this study.}
   \label{fig:6}
 \end{figure}

 Figure~\ref{fig:6} shows the distribution of borehole radius and length among the 20 detector instances.
 
 For both crystal length and crystal radius, we sampled four values above and four below the actual value for each detector, giving nine values per parameter including the original value. For each of the other three parameters, we sampled one value above and one below the original value, giving three values per parameter including the original. Taking all possible combinations yielded 2,187 parameter sets per detector. We generated a total of 43,740 sets of geometrical parameters for the 20 detectors and obtained the corresponding FEPE curves through Monte Carlo simulations to form the training dataset.
 
 \subsubsection{Evaluation of the neural network}
 
 The network predicts the three key geometrical parameters. During training, we used the available pairs of detector parameter sets and FEPE curves to adjust the network weights and evaluated the differences between the predicted parameters and their “true” values. In practice, when working with experimental data, we need to characterize the detector by determining parameter values that represent its measured response. The aim is for the FEPE curve simulated with the characterized parameters to agree with the experimental curve. The predicted parameters themselves need not match their “true” values.
 
 Accordingly, we used the experimental data from the 13 detectors as the test set and reserved 10\% of the 43,740 simulated pairs of parameter sets and FEPE curves for validation. After training, we supplied the network with the experimental FEPE curves and fixed parameters of the 13 detectors to obtain predictions of the detector model parameters. We then used these parameters in Monte Carlo simulations to assess how well the simulated FEPE curves agreed with the experimental curves used as inputs.
 
 For the 10\% of the simulated parameter sets and corresponding efficiency responses reserved for validation, we likewise used the predicted parameters in Monte Carlo simulations and performed the same evaluation. All FEPE differences reported in the Results section~(\ref{sec:results}) were evaluated within this framework.
 
\begin{figure}[pos=!htbp]
   \centering
   \includegraphics[width=0.84\linewidth]{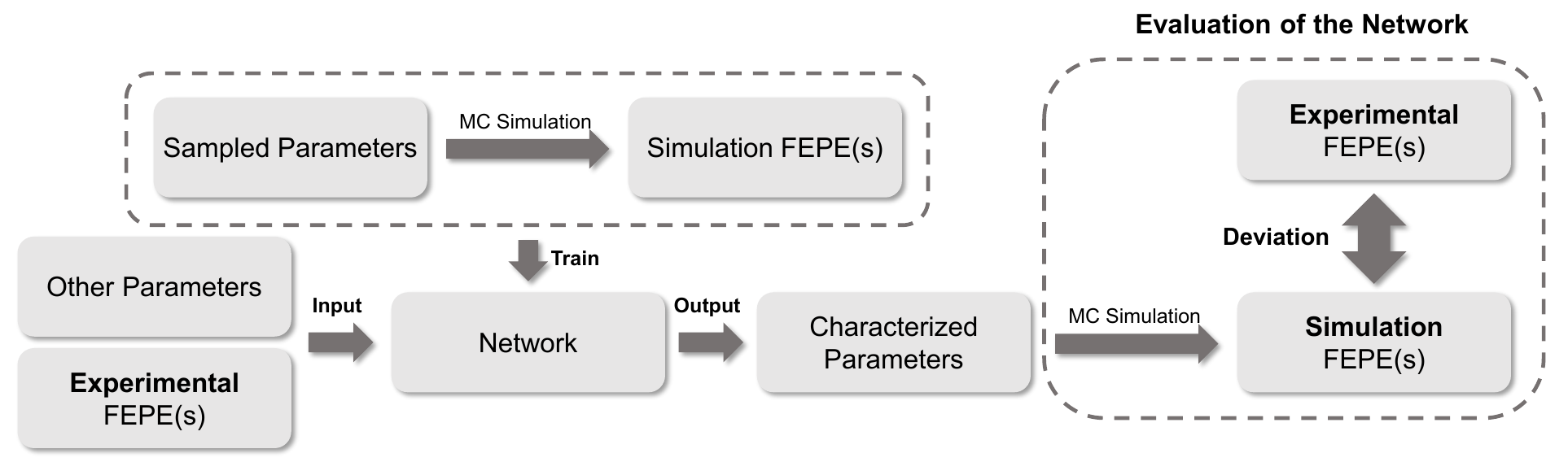}
   \caption{Training and evaluation procedure for the neural network.}
   \label{fig:7}
 \end{figure}

 Figure~\ref{fig:7} illustrates the evaluation framework.
 
 This evaluation procedure reflects the practical aim of detector characterization and the fact that agreement in parameters and agreement in response are not equivalent. For example, a small change in dead-layer thickness may shift the low-energy region of the FEPE curve enough for the detector to fail the characterization criterion.
 
 \FloatBarrier
 \subsubsection{Design of the regularization and penalty terms}
 
 We trained the network on simulated data and applied it to experimental FEPE curves. To account for differences in the features of simulated and experimental data and to guide the network toward reasonable parameter values consistent with physical priors, we included regularization and penalty terms in training.
 
 We implemented L1 and L2 regularization as follows.
 \begin{equation}
   \mathcal{R}_{L1}=\sum_{g=1}^{5}\alpha_g\sum_{\theta\in\Theta_g}|\theta|
 \end{equation}

 \begin{equation}
   \mathcal{R}_{L2}=\sum_{g=1}^{5}\alpha_g\sum_{\theta\in\Theta_g}\theta^2
 \end{equation}
 Here, $\Theta_g$ contains the weights and biases in group $g$. The five groups correspond, in order, to the high-, intermediate-, and low-energy branches of the first hidden layer of the main MLP and the two subsequent hidden layers. The group coefficients are $(\alpha_1,\ldots,\alpha_5)=(0.001,0.05,0.01,0.05,0.001)$. The weighting factors for the L1 and L2 regularization terms, $\lambda_{L1}$ and $\lambda_{L2}$, respectively, were both scanned as hyperparameters.
 
 We introduced two penalties, the self-cancelling adjustment penalty and the dead-layer error penalty, defined respectively as follows.
 \begin{equation}
   \begin{aligned}
     \mathcal{P}_1 &= \frac{1}{N}\sum_{i=1}^{N}m_i\left(|e_{ih}|+|e_{ir}|+|e_{it}|\right),\\
     m_i &= \begin{cases}
       1, & e_{ir}e_{it}>0,\ e_{ih}e_{ir}<0,\ e_{ih}e_{it}<0,\\
       0, & \text{otherwise}.
     \end{cases}
   \end{aligned}
 \end{equation}

 \begin{equation}
   \mathcal{P}_2=\frac{1}{N}\sum_{i=1}^{N}|e_{it}|
 \end{equation}
 Here, $N$ is the number of samples in the current batch. For sample $i$, $e_{ih}$, $e_{ir}$, and $e_{it}$ are the standardized predicted values minus the standardized true values for crystal length, crystal radius, and dead-layer thickness, respectively. The weighting factors for the self-cancelling adjustment penalty and the dead-layer error penalty, $\lambda_{P1}$ and $\lambda_{P2}$, respectively, were both scanned as hyperparameters. The total loss during network training was
 \begin{equation}
   \begin{aligned}
     \mathcal{L}
     &=\frac{1}{3N}\sum_{i=1}^{N}\left(e_{ih}^2+e_{ir}^2+e_{it}^2\right)\\
     &\quad+\lambda_{L1}\mathcal{R}_{L1}+\lambda_{L2}\mathcal{R}_{L2}\\
     &\quad+\lambda_{P1}\mathcal{P}_1+\lambda_{P2}\mathcal{P}_2
   \end{aligned}
 \end{equation}
 
 We introduced the self-cancelling adjustment penalty to prevent the network from producing pathological solutions. Increasing the crystal radius can increase the detection efficiency for gamma rays across the entire energy range. Increasing the dead-layer thickness can reduce the detection efficiency for relatively low-energy photons, while decreasing the crystal length can reduce it for relatively high-energy photons. For example, if the crystal radius and dead-layer thickness are increased while the crystal length is decreased, the FEPE curve may change very little and still meet the acceptance criterion.
 
 In manual parameter adjustment, operators generally select one of the three parameters to adjust first based on the overall difference between the simulated and experimental curves. They then make finer adjustments based on the residual differences. They rarely repeat the same pattern of adjustments to the point where the parameters deviate too far from their original values.
 
 We sought to prevent the network from producing pathological solutions that deviate too far from the “original” or “reasonable” parameter values. Although these solutions may reproduce the experimental FEPE response under certain measurement scenarios, they offer limited generalizability and physical interpretability.
 
 The dead-layer error penalty placed greater weight on agreement in dead-layer thickness during training. This improved agreement in the low-energy region between the FEPE curves simulated with the predicted parameters and the experimental curves.
 
 \subsubsection{Network training and prediction}
 
 We trained the network using PyTorch 2.5.0. Before training, we standardized the inputs and outputs of the training set separately and saved the standardization parameters for use during prediction.
 
 Both training and prediction were performed using CUDA 12.4 on a single GTX 1660 SUPER GPU.
 
 \section{Results}\label{sec:results}
 
 \subsection{Effects of the characterized parameters on FEPE}
 
 We first sampled crystal length, crystal radius, and dead-layer thickness around the original parameter values of one detector. For each parameter, we sampled values both above and below the original value.
 
 \begin{figure}[pos=!htbp]
   \centering
   \includegraphics[width=16cm]{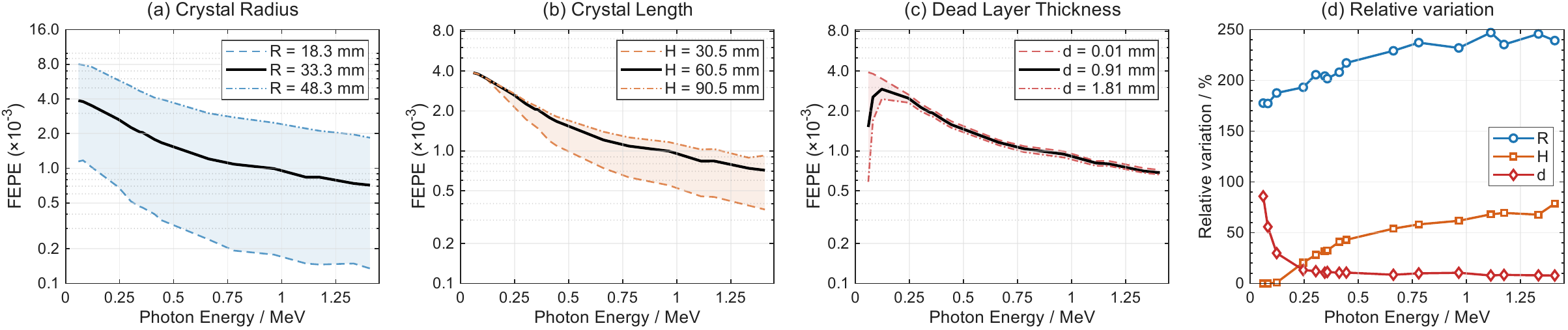}
   \caption{Effects of adjusting the three characterized geometrical parameters selected for characterization on the FEPE curve.}
   \label{fig:8}
 \end{figure}
 
 As shown in Fig.~\ref{fig:8}, adjusting the three characterized parameters produced marked changes in the detector FEPE for gamma rays in the energy range of interest.
 
 Changing the crystal radius affected FEPE across the entire energy range of interest. In the point-source geometry considered here, the crystal subtends a larger solid angle at the source as its radius increases. The isotropically emitted gamma rays are therefore more likely to strike the crystal, increasing FEPE.
 
 When the crystal length was varied, the change in FEPE was greater at higher photon energies. As the crystal length increases, photons traverse a greater mass thickness along the detector axis. This increases the probability that they will undergo a photoelectric interaction and contribute a count to the full-energy peak.
 
 Changing the dead-layer thickness had a greater effect on FEPE for relatively low-energy photons. As the dead layer on the germanium crystal surface becomes thicker, low-energy photons must traverse a greater mass thickness before reaching the sensitive volume of the crystal. They are therefore less likely to reach this volume, which reduces FEPE at lower energies.
 
 These results show that by adjusting the three parameters, we can represent either the difference between the simulated detector response and the response obtained with the nominal parameters or changes in the response over time. This allows us to characterize the detector geometry so that it reproduces the experimental response.
 
 \subsection{Hyperparameter scan for the penalty function}
 
 The penalty function included two regularization terms and two penalty terms. We scanned their weights as hyperparameters, training the network for every combination of the values listed in Table~\ref{tab:2}. Following the evaluation framework described in Methods (Section~\ref{sec:methods}), we ran Monte Carlo simulations with the parameters predicted by each trained network on the test set. We then evaluated the differences between the simulated FEPE curves and the experimental curves used as inputs.
 
 \begin{table}[pos=!htbp]
   \caption{Weights of the regularization and penalty terms evaluated in the hyperparameter scan.}
   \label{tab:2}
   \centering
   \setlength{\tabcolsep}{3pt}
   \begin{tabular*}{\columnwidth}{@{\extracolsep{\fill}}lcl@{}}
     \toprule
     Regularization or penalty term & Weight & Values tested \\
     \midrule
     L1 regularization                  & $\lambda_{L1}$ & 0, 0.1, 1, 5 \\
     L2 regularization                  & $\lambda_{L2}$ & 0, 0.1, 1, 5 \\
     Self-cancelling adjustment penalty & $\lambda_{P1}$ & 0, 1, 5 \\
     Dead-layer error penalty           & $\lambda_{P2}$ & 0, 1, 5 \\
     \bottomrule
   \end{tabular*}
 \end{table}
 
 We evaluated the mean, median, and maximum absolute relative differences and the number of points at which the absolute relative difference exceeded 10\%.
 
\begin{figure}[pos=!htbp]
   \centering
   \includegraphics[width=16cm]{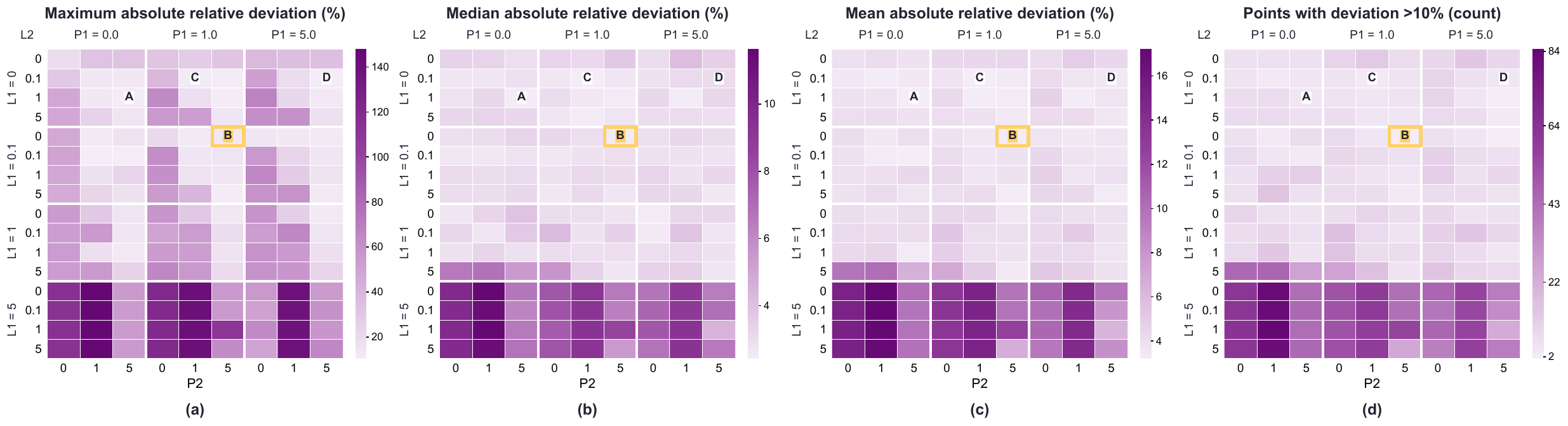}
   \caption{Maximum~(a), median~(b), and mean~(c) absolute relative differences in FEPE and the number of points with an absolute relative difference greater than 10\%~(d) on the test set for different weights of the regularization and penalty terms.}
   \label{fig:9}
 \end{figure}

 The hyperparameter scan showed that excessively high weights for L1 and L2 regularization could impair network performance on the test set. Moderate increases in the weights of the self-cancelling adjustment penalty ($\mathcal{P}_1$) and the dead-layer error penalty helped improve performance on the test set (Fig.~\ref{fig:9}).
 
 Based on network performance across these four metrics, we selected four candidate hyperparameter combinations and summarized the results in Table~\ref{tab:3}.
 
 \begin{table}[pos=!htbp]
   \caption{Network prediction performance for the candidate hyperparameter combinations.}
   \label{tab:3}
   \centering
   \setlength{\tabcolsep}{3pt}
   \begin{tabular*}{\textwidth}{@{\extracolsep{\fill}}lccccc@{}}
     \toprule
     Combination & $(\lambda_{L1},\lambda_{L2},\lambda_{P1},\lambda_{P2})$
       & \shortstack{Mean absolute\\relative\\difference (\%)}
       & \shortstack{Maximum\\absolute relative\\difference (\%)}
       & \shortstack{Number of points\\with an absolute\\relative difference\\$>10\%$}
       & \shortstack{Median absolute\\relative\\difference (\%)} \\
     \midrule
     Control & $(0,0,0,0)$   & 3.868 & 18.410 & 6 & 3.366 \\
     A       & $(0,1,0,5)$   & 3.204 & 10.891 & 4 & 2.491 \\
     B       & $(0.1,0,1,5)$ & 3.273 & 12.950 & 2 & 2.526 \\
     C       & $(0,0.1,1,1)$ & 3.248 & 11.498 & 3 & 2.429 \\
     D       & $(0,0.1,5,5)$ & 3.496 & 10.351 & 4 & 3.043 \\
     \bottomrule
   \end{tabular*}
 \end{table}
 
 We selected combination B for the final network because it yielded the fewest points that failed the characterization criterion on the first attempt (absolute relative difference $>10\%$).
 
 \subsection{Network training}
 
\begin{figure}[pos=!htbp]
   \centering
   \includegraphics[width=0.65\linewidth]{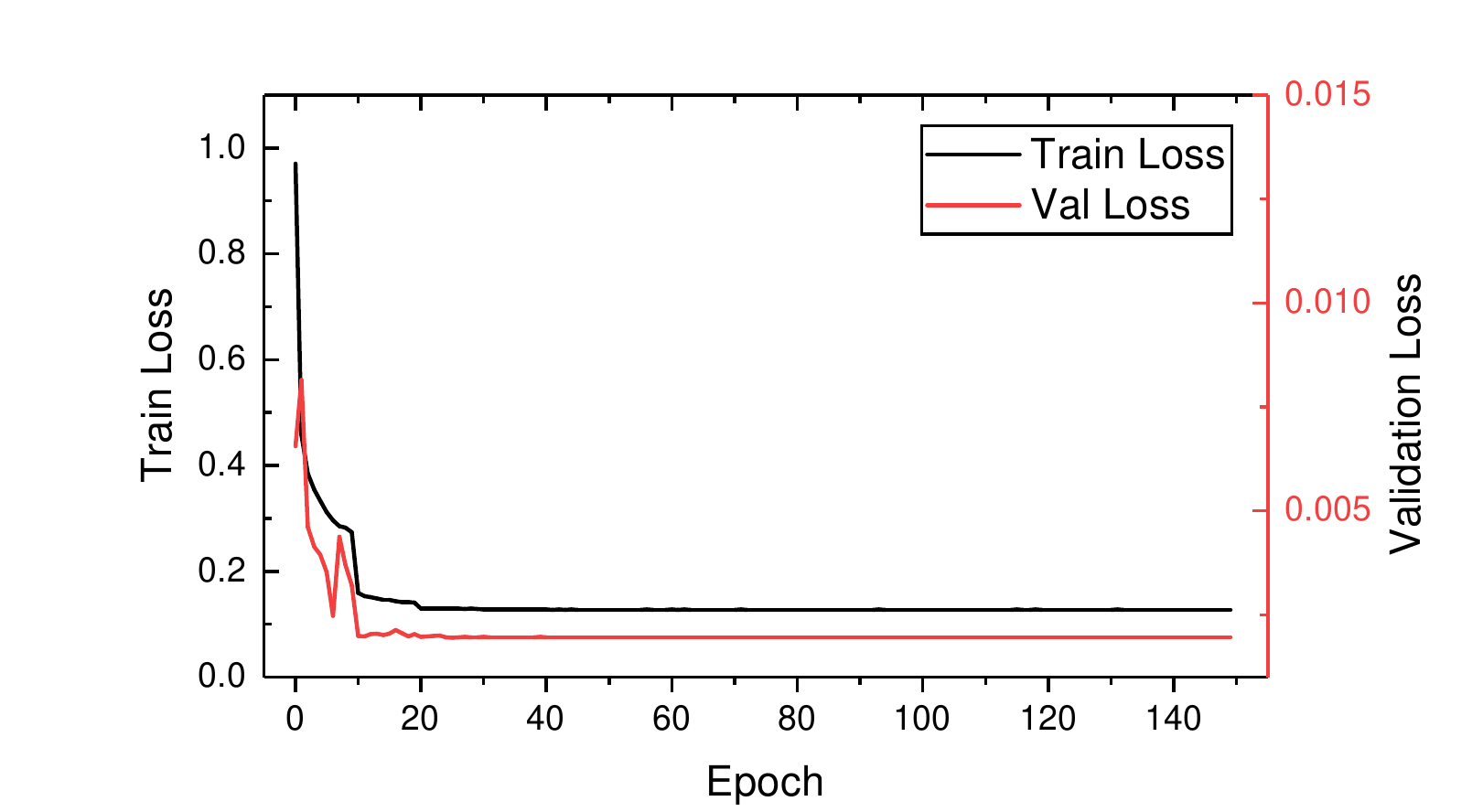}
   \caption{Training and validation losses for the network trained with an L1 regularization weight of 0.1, no L2 regularization, a self-cancelling adjustment penalty weight of 1, and a dead-layer error penalty weight of 5.}
   \label{fig:10}
 \end{figure}

 During training, the network continually adjusted its weights and ultimately learned the relationship between the parameters of the single-ended coaxial HPGe detector model and the FEPE curve. Figure~\ref{fig:10} shows the training and validation losses.
 
 Both the training and validation losses decreased during training and gradually leveled off in the later stages. Training ran for 150 epochs, and the network produced parameter predictions for the training, validation, and test sets.
 
 \subsection{Evaluation of the network outputs}
 
 \subsubsection{Validation set}
 
 We randomly selected 10\% of the 43,740 simulated pairs of detector parameter sets and FEPE curves for validation and used the remainder to train the network. For each of the 4,374 validation cases, the network used the fixed detector parameters and the simulated FEPE curve to predict the parameters to be adjusted.
 
\begin{figure}[pos=!htbp]
   \centering
   \includegraphics[width=0.64\linewidth]{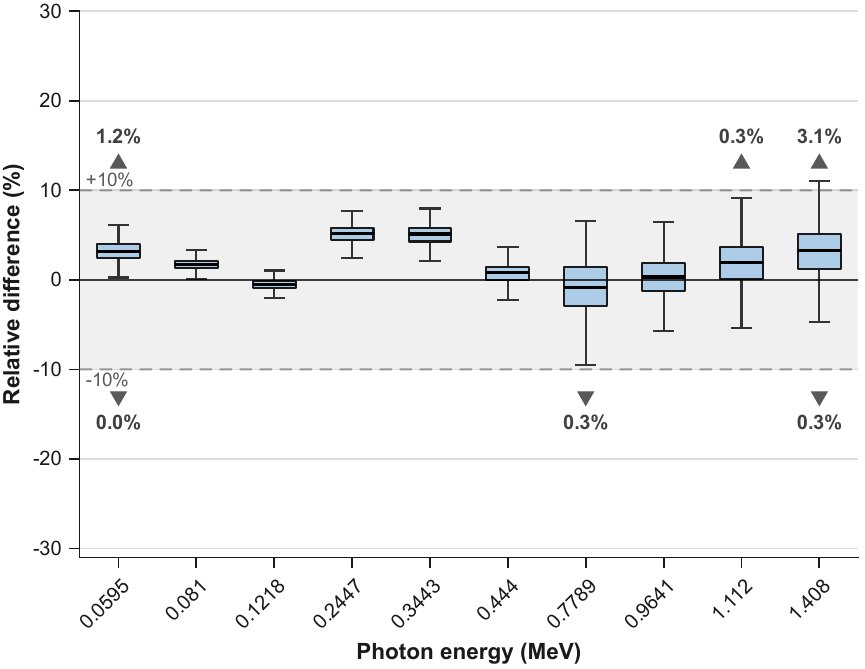}
   \caption{Relative differences between the FEPE values simulated using the parameters predicted by the trained network and the input FEPE values for the validation set (simulated data).}
   \label{fig:11}
 \end{figure}

 We used the parameters predicted on the validation set in Monte Carlo simulations to obtain the corresponding FEPE curves. We then evaluated the differences between these curves and the original input curves at the 10 energies. Figure~\ref{fig:11} shows these differences.
 
 On the validation set, the FEPE curves obtained with the predicted parameters agreed with the simulated input curves. Absolute relative differences in FEPE greater than 10\% occurred in some cases at only 4 of the 10 energies. These energies lay at the low and high ends of the energy range, indicating some error in the network predictions of dead-layer thickness and crystal length on the validation set.
 
 We also found larger differences in efficiency at \SI{0.0595}{\mega\electronvolt} than at the higher energies. The efficiency at this energy is particularly sensitive to dead-layer thickness, indicating that accurate prediction of dead-layer thickness is an important objective for the network in this task.
 
 \subsubsection{Test set}
 
 The test set comprised 13 detectors with experimental FEPE curves. For each detector, we supplied the experimental FEPE values at the 10 energies and the fixed detector parameters to the network. We then used the predicted characterized parameters in Monte Carlo simulations to obtain the simulated FEPE curve for the characterized detector.
 
\begin{figure}[pos=!htbp]
   \centering
   \includegraphics[width=0.64\linewidth]{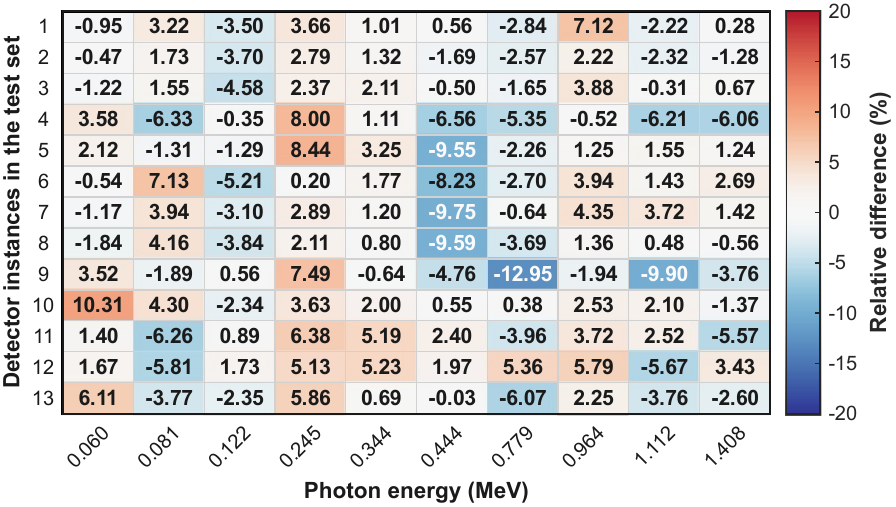}
   \caption{Relative differences between the FEPE values simulated using the parameters predicted by the trained network and the input FEPE values for the test set (experimental data).}
   \label{fig:12}
 \end{figure}

 Figure~\ref{fig:12} shows the FEPE differences for all 130 detector-energy pairs, covering 10 energies for each of the 13 detectors.
 
 The network performed well on the test set. The absolute relative difference exceeded 10\% for only 2 of the 130 detector-energy pairs, and 11 detectors could be characterized directly using the network predictions.
 
 For detector \#9, a slight increase in crystal length would raise FEPE for relatively high-energy photons and bring the absolute relative difference at \SI{0.779}{\mega\electronvolt} below 10\%. For detector \#10, a slight increase in dead-layer thickness would change FEPE at \SI{0.060}{\mega\electronvolt} enough to meet the criterion. In each case, a simple adjustment to a single parameter predicted by the network would readily bring the simulated FEPE curve into agreement with the experimental curve.
 
 On the test set, the FEPE curves simulated with the predicted parameters agreed well with the experimental curves at relatively low energies. This indicates that the network can predict the crystal dead-layer thickness with reasonable accuracy from experimental FEPE curves and is suited to detector characterization.
 
 \section{Discussion}
 
 The key geometrical parameters of a detector form the basis for simulating its response in different measurement scenarios. Once a detector has been experimentally calibrated in a particular measurement scenario, its parameters need to be adjusted based on the experimental results. This provides a geometrical representation that reproduces the measured response and allows the calibration to be extended to practical measurement scenarios. Previously, this adjustment and characterization process required operators to rely on experience and physical priors to try different parameter values and repeat the simulations until the results agreed with the measurements. The process was time-consuming and highly dependent on operator expertise. In this study, we proposed using a trained neural network to determine the key geometrical parameters of a detector from its experimental FEPE calibration curve.
 
 Our approach is based on the choice of network and the design of its architecture. We considered an MLP with physical priors suitable for this task. We incorporated these priors into the network architecture through sparse connections. We also introduced regularization terms and problem-specific penalty terms during training and selected their weights based on the hyperparameter scan. Together, these measures enabled the network to make more accurate and reasonable predictions. The validation set comprised 4,374 simulated detector parameter sets with 10 photon energies per set. Across all these points, only 0.52\% had an absolute relative difference in FEPE greater than 10\%. On the test set, with experimental inputs from 13 actual detectors, the absolute relative difference exceeded 10\% for only 2 of the 130 detector-energy pairs. These results indicate that the trained network is suited to generating detector parameters and characterizing detectors.
 
 Since the experimental data were insufficient to train the network, we proposed scanning the parameters of individual detectors to generate detector parameter sets and the corresponding simulated FEPE curves. This approach generates multiple new parameter sets around the actual geometrical parameters of each detector. It shows how FEPE changes when one geometrical parameter varies or several parameters vary together, allowing the network to learn the numerical relationship between detector parameters and efficiency. This approach requires the network to be trained on simulated data and applied to experimental data. The network must therefore account for differences in the features of the two types of data.
 
\begin{figure}[pos=!htbp]
   \centering
   \includegraphics[width=0.64\linewidth]{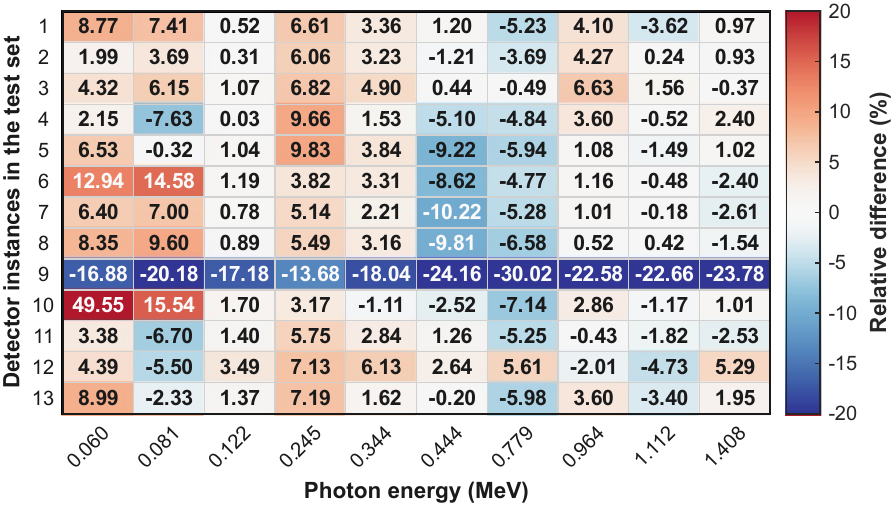}
   \caption{Test set performance of a sparsely connected MLP with only one hidden layer and no MLP-based feature-weighting heads.}
   \label{fig:13}
 \end{figure}

 Networks with different architectures vary in their ability to generalize from simulated to experimental data. A sparsely connected MLP with a single hidden layer that we trained previously performed similarly to the network proposed here on the validation set (simulated data) but performed considerably worse on the test set (experimental data). For some detectors, the FEPE curves simulated with the characterized parameters differed markedly from the experimental curves (Fig.~\ref{fig:13}). The differences were particularly large for relatively low-energy photons, indicating poor prediction of dead-layer thickness.
 
 On the test set, we observed a common pattern in the differences between the FEPE values simulated using the network-predicted parameters and the measured values at \SI{0.444}{\mega\electronvolt}. For four detectors, the simulated values were more than 8\% below the experimental values. This is because the branching ratio of the \SI{0.44396}{\mega\electronvolt} line of $^{152}\mathrm{Eu}$ is only 2.87\%, and the same radionuclide has another line at \SI{0.44401}{\mega\electronvolt} with a branching ratio of 0.298\%. With a radionuclide source and a fixed measurement time, the \SI{0.444}{\mega\electronvolt} peak has few counts and is difficult to read from the spectrum. The experimental uncertainty reported for this peak was higher than for the other peaks. We observed a similar problem at \SI{0.245}{\mega\electronvolt}, another weak line of the same radionuclide. Its branching ratio of 7.55\% is the second lowest among the eight $^{152}\mathrm{Eu}$ peaks of interest in this study. At this energy, the absolute relative difference between simulation and experiment exceeded 5\% for 6 of the 13 detectors.
 
 Detector characterization is an inverse problem in which the detector model is inferred from the response. In our parameterized model for single-ended coaxial HPGe detectors, several combinations of parameters can satisfy the acceptance criterion for the same detector response. The criterion requires an absolute relative difference of less than 10\% between simulated and experimental responses. We believe that characterization should focus on values close to the nominal parameters or those obtained in a previous characterization. In other words, the model parameters output by the network should not deviate too far from the values already available. However, we did not use the “nominal parameters” or “parameters before adjustment” as network inputs because no such values exist for the simulated detector parameter sets in the training set. Generating “nominal parameters” by random sampling would fail to capture how detector responses drift in practice. We chose to let the network learn the numerical relationship between efficiency and parameters directly and used the self-cancelling adjustment penalty to discourage solutions that meet the criterion but lack physical interpretability.
 
 We studied only one detector type, the single-ended coaxial HPGe detector. However, our framework for simulating and modeling the relationship between detector parameters and response is broadly applicable. The proposed network has far fewer parameters than large machine learning or artificial intelligence models. Its forward pass can run on a CPU, and we trained it on a single consumer-grade GPU. In the future, network-based detector characterization could be applied to a variety of detector models and parameter-response relationships. It could extend the use of detectors without relying heavily on manual work, operator expertise, or computational resources for Monte Carlo transport.
 
 \section{Conclusion}
 
 We proposed a method that uses a trained neural network to generate the key geometrical parameters of a single-ended coaxial HPGe detector from its experimental FEPE curve. The network is a sparsely connected MLP that takes the fixed geometrical parameters and the experimental FEPE curve as inputs and predicts the crystal length, crystal radius, and dead-layer thickness in the detector model. To generate the training set, we sampled parameter values around those of 20 actual HPGe detectors and used Monte Carlo simulations to calculate the corresponding FEPE values. On the validation set of simulated data, the network correctly predicted the geometrical parameters of interest. For the experimental calibration data from 13 detectors, the absolute relative difference in FEPE exceeded 10\% for only 2 of the 130 detector-energy pairs. These results show that the network can characterize detectors from experimental data and that the relationship between parameters and efficiency learned from the simulated training data generalizes to experimental data with different numerical characteristics.

 \printcredits

 \section*{Data availability}
 Data will be made available on request.

 \section*{Acknowledgements}

 This work has been supported by the National Key R\&D Program of China (Grant No. 2024YFC2419400) and National Natural Science Foundation of China (Grant No. 12375312).

 \ifnum\reviewversion=0 \clearpage\fi
 \setlength{\bibsep}{2pt}
 \bibliographystyle{elsarticle-num}
 \bibliography{manuscript}
 
 \end{document}